\documentclass[twocol]{arXiv}
\usepackage{sidecap}
\sidecaptionvpos{figure}{t}
\renewcommand{\thefigure}{{\bf \arabic{figure}}}
\renewcommand{\thetable}{{\bf \arabic{table}}}

\usepackage[
    papersize={8.5in,11in},
    twoside=false,
    inner=1.7cm, outer=1.7cm,
    top=2.5cm, bottom=1cm,
    footskip=1cm,
    nomarginpar,
]{geometry}

\usepackage{booktabs}
\usepackage{graphicx}%
\usepackage{amsmath,amssymb,amsfonts}%
\usepackage[separate-uncertainty = true, multi-part-units=single]{siunitx}%
\newcommand{\modeltablefont}{\fontsize{9}{11}\selectfont}
\newcommand{\modeltablenotes}{\fontsize{8}{10}\selectfont}
\newcolumntype{L}[1]{>{\raggedright\arraybackslash}p{#1}}
\newcolumntype{C}[1]{>{\centering\arraybackslash}p{#1}}

\title{Radiative Forcing and Adjustments in the Observed Increase in Earth's Energy Imbalance}

\authors{
    Senne Van Loon${}^{1,\ast}$\correspondingauthor{
        Senne Van Loon; senne.van\_loon@colostate.edu;
    },
    Maria Rugenstein${}^{1}$, 
    Norman G. Loeb${}^{2}$
}
\affiliation{
    ${}^{1}$Department of Atmospheric Science, Colorado State University, Fort Collins, Colorado, USA\\
    ${}^{2}$NASA Langley Research Center, Hampton, Virginia, USA
}

\abstract{\boldmath%
During 2001-2025, instantaneous radiative forcing increased mainly in the longwave, yet Earth's energy imbalance grew because the planet absorbed more sunlight. We use a neural network trained on climate model simulations to estimate the radiative response to observed surface temperature patterns. We subtract this response from satellite fluxes to estimate effective radiative forcing, then subtract instantaneous forcing to infer forcing adjustments. Shortwave adjustments account for $0.70\,[0.27,1.12]\,\mathrm{W\,m^{-2}}$ of the observed $0.88\,[0.56,1.19]\,\mathrm{W\,m^{-2}}$ per decade increase in absorbed sunlight (90\% intervals). In the longwave, our central estimates indicate that adjustments nearly offset the increase in instantaneous forcing. Effective radiative forcing thus increased almost entirely in the shortwave. Over 2001-2019, radiative response trends in coupled and atmosphere-only models span our global estimate, but models generally underestimate the shortwave forcing trend, particularly in the Southern Hemisphere. Understanding what sets the magnitude of forcing adjustments would help assess how long Earth's growing energy imbalance will persist. %
\\\\%
\unboldmath\textnormal{\textit{Plain Language Summary:} 
Satellite observations show that from 2001 to 2025, Earth absorbed more sunlight and lost more heat to space. Sunlight absorption increased more than heat loss, so Earth gained energy at an increasing rate. Why did this extra energy come from sunlight when rising greenhouse gas concentrations mainly act by trapping heat? Greenhouse gases and aerosols can change the atmosphere even at constant surface temperature. For example, aerosols can change cloud properties and thus how much sunlight clouds reflect. Forcing adjustments are changes that a forcing agent (e.g., CO$_2$ or aerosols) causes beyond its direct radiative effect, independent of surface temperature changes. We use satellite measurements and climate simulations to estimate how much these adjustments contributed to Earth's growing energy imbalance. We find that these adjustments explain most of the increase in absorbed sunlight. They also reflected more heat to space, largely offsetting the extra heat trapped directly by greenhouse gases. After accounting for effects mediated by surface warming, we find that absorbed sunlight increased more over 2001-2019 in observation-derived data than in most climate models, especially in the Southern Hemisphere. Understanding what caused these adjustments would help us judge whether their effects on Earth's energy gain are likely to last.%
\\\\%
\textit{Key points:}\\
$\bullet$\kern0.5em Shortwave adjustments, a component of effective radiative forcing (ERF), dominated the 2001-2025 increase in Earth's energy imbalance\\
$\bullet$\kern0.5em The longwave ERF trend is nearly zero due to cancellation between instantaneous radiative forcing and adjustments\\
$\bullet$\kern0.5em Climate models reproduce trends in radiative response to warming but underestimate ERF, mainly in the southern hemisphere shortwave fluxes
}}

\begin{document}
\maketitle

\section{Introduction}

Earth's energy imbalance (EEI, $N$), the difference between incoming and outgoing radiation at the top of the atmosphere (ToA), has increased over the past 25 years \citep{Loeb21,Loeb24,Hakuba24,Mauritsen25}. Most of this increase comes from greater absorption of shortwave (SW) radiation, partly offset by increased emission of longwave (LW) radiation. 

To distinguish changes driven by external perturbations from those associated with surface warming, we separate the global radiation budget into forcing, adjustments, and the radiative response to warming. External perturbations, such as changes in atmospheric composition (including greenhouse gases, anthropogenic aerosols, and volcanic aerosols), land use, or solar irradiance, can alter Earth's radiation budget \citep{Ramanathan75,Quaas24}. Their immediate effect on ToA radiation is the instantaneous radiative forcing \citep[IRF, $I$;][]{Hansen97}. These perturbations also induce adjustments in the atmosphere and at the surface that are not mediated by surface warming, such as changes in atmospheric temperature, water vapor, clouds, and surface reflectivity \citep[e.g.,][]{Andrews08,Gregory08}. For example, increasing CO$_2$ cools the stratosphere through enhanced longwave emission even at fixed sea surface temperatures. The radiative effects of these adjustments ($A$) combine with IRF to give the effective radiative forcing \citep[ERF, $F=I+A$;][]{Sherwood15}. A positive ERF drives surface warming, which in turn alters radiative fluxes through feedbacks that damp or amplify the warming \citep{Gregory04}. These temperature-mediated changes constitute the radiative response ($R$). Together, ERF and the radiative response determine the net energy imbalance
\begin{equation}
    N = F + R = I + A + R.
\end{equation}
Definitions of forcing, adjustments, and feedbacks differ in how they partition the radiative effect of a given process \citep{Sherwood15,Quaas24}. Separating these contributions helps explain what drives EEI increase \citep{Raghuraman21,Hodnebrog24,Stevens26} and may help predict its evolution. This is challenging because observations alone do not separate these contributions, and coupled climate models tend to underestimate the recent increase in EEI \citep{Schmidt23,Olonscheck24}.

Observations of EEI combine forcing, adjustments, and the response to warming. One approach to estimating IRF uses radiative transfer calculations to isolate the effects of observed changes in atmospheric composition and solar irradiance \citep{Thorsen18,Loeb25}. Another uses radiative kernels to subtract the combined radiative effects of feedbacks and adjustments from observed radiation changes \citep{Kramer21}. ERF can instead be estimated by removing the radiative response to observed surface warming from EEI \citep{Andrews20,VanLoon25}. Separating ERF into its SW and LW components shows that its increase since 2010 has occurred mainly in SW radiation \citep{Yukimoto26}. What remains less clear is how much adjustments contribute to these changes, and whether they strengthen or offset IRF in SW and LW radiation.

Here, we estimate how much radiative adjustments contributed to changes in Earth's energy budget during 2001-2025. We separate the observed SW and LW trends into IRF, adjustments, and the radiative response to surface warming, both globally and for each hemisphere. We find that IRF increased mainly in the LW, whereas ERF increased almost entirely in the SW. We compare these estimates with climate models to explain differences between observed and simulated EEI trends.

\section{Data and Methods}

We use a convolutional neural network (CNN) to estimate the radiative response $R$ from global maps of annual near-surface temperature anomalies (${\bf T}$), following \cite{Rugenstein25,VanLoon25,VanLoon26}. We train the CNN on coupled \textit{historical} CMIP6 simulations and apply it to observed surface temperature reconstructions. Combining predicted $R$ with observed $N$ gives ERF \citep[$F=N-R$; see][]{VanLoon25}. Subtracting observation-based IRF from ERF gives the adjustments, $A=F-I$. The residual includes forcing omitted from $I$, variability in $N$ unrelated to surface temperature, and errors in $N$, $R$, and $I$. We train a separate CNN for each combination of flux (net, SW, LW) and region [global, Northern Hemisphere (NH), Southern Hemisphere (SH)]. Once trained, the CNNs estimate $R$ directly from reconstructed temperature changes over land and ocean up to present day. This avoids separate atmosphere-only simulations, in which land temperatures evolve freely and updates often follow model intercomparison schedules.

\subsection{Training CNNs on coupled Earth system model data}

We use \textit{historical} simulations from eight coupled general circulation models (GCMs), each with at least 20 initial-condition members (Table~S1). We use annual $2\,{\rm m}$ temperature (tas, with bold ${\bf T}$ denoting a spatial field) over land and ocean and ToA radiative fluxes for 1851-2014. Downward fluxes are positive. The net radiative imbalance is $N={\rm rsdt}-{\rm rsut}-{\rm rlut}$, with SW and LW components $N_{\rm SW}={\rm rsdt}-{\rm rsut}$ and $N_{\rm LW}=-{\rm rlut}$. We calculate each GCM's radiative response as $R=N-F$, where $F$ is the model's ERF estimated from \textit{piClim-histall} experiments \citep[atmosphere-only simulations with historical forcing agents and fixed climatological sea surface temperature (SST) and sea-ice boundary conditions,][]{Pincus16}.

Temperature fields are bilinearly regridded to a common $2.8^\circ\times2.8^\circ$ grid. We use cosine latitude weighting to average fluxes globally and within each hemisphere. Anomalies are relative to 2001-2014, when historical simulations overlap the satellite record.

For each GCM, we randomly select 14 ensemble members for training, three for validation, and three for testing. We train ten CNN realizations with different random initializations and member selections. We use the architecture of \cite{VanLoon25,VanLoon26}, minimize mean squared error, and stop training when validation loss stops decreasing. We retain both the forced signal and internal variability in the training data. Including historical warming reduces the need to extrapolate from internal variability alone when estimating the radiative response to recent warming \citep[as in][]{VanLoon25}. To test sensitivity to training data, we repeat the analysis using CNNs trained on internal variability only, obtained by removing each GCM's ensemble mean for each year from the ${\bf T}$ and $R$ fields, leaving our conclusions unchanged (Figs~S1-S3). When we withhold each model in turn, trend errors vary by model and can partly cancel between SW and LW (Fig.~S5). We use these errors to estimate uncertainty in observation-based trends (Section~\ref{sec:trends}).

\subsection{Observational estimates of the radiative budget terms}

We apply the trained CNNs to six spatially complete surface temperature reconstructions (Table~S4). Reanalyses [ERA5 \citep{Hersbach20}, MERRA-2 \citep{Gelaro2017}, and JRA-3Q \citep{Kosaka24}] provide $2\,{\rm m}$ air temperature and NOAAGlobalTemp \citep{NOAAGlobalTemp}, HadCRUT5 \citep{Morice21}, and DCENT-I \citep{Chan26} combine SST with land surface air temperature for a global reconstruction of ${\bf T}$. We calculate annual anomalies relative to 2001-2014 and bilinearly regrid them to the training grid.

For each reconstruction, we average the ten CNN predictions to obtain annual $R$ for 1985-2025. We interpret $R$ as the combined radiative response to the observed surface temperature pattern, including temperature, water vapor, cloud, and surface albedo feedbacks associated with forced warming and internal variability. Because the CNN is trained on near-surface temperature over land and ocean, $R$ includes the radiative effect of land surface temperature changes, typically considered an adjustment for technical reasons \citep{Quaas24}, although it is conceptually more logical to include in $R$ as done here.

We use observation-based IRF ($I$) estimates from the partial radiative perturbation (PRP) analysis of \cite{Loeb25} for 2001-2025. The PRP method estimates the radiative effects of changes in individual atmospheric and surface properties using radiative transfer calculations \citep{Thorsen18}. Here, $I$ includes forcing from solar variations, trace gases, and aerosols (including aerosol-radiation interactions), but excludes aerosol-cloud interactions.

We combine these predictions with $N$ from CERES-EBAF for 2001-2025 \citep{Loeb18} and DEEP-C for 1985-2000 \citep{Allan14,Liu20}. All fluxes are anomalies relative to 2001-2014.

We calculate $F=N-R$ and $A=F-I$ for each year and temperature reconstruction. The residual $A$ includes radiative adjustments in stratospheric and tropospheric temperature, water vapor, clouds, and surface properties (including surface albedo changes not mediated by surface temperature) \citep{Smith18,Quaas24}. Because PRP excludes aerosol-cloud interactions, our definition of $A$ includes both the Twomey effect \citep[the change in cloud reflectivity with droplet number at fixed liquid water path, often assigned to $I$;][]{Quaas24} and subsequent adjustments in cloud water path and cover. As residuals, $F$ and $A$ inherit radiative variability the CNN misses (e.g., atmospheric noise in $N$). This affects their interannual variability but likely has little effect on their long-term trends \citep{Raghuraman21}.

\subsection{Trends and uncertainty}\label{sec:trends}

We estimate 2001-2025 linear trends (denoted by overdots) from annual values using ordinary least squares. Our central $\dot{R}$ estimate averages across six temperature reconstructions and ten CNN realizations. To estimate CNN prediction uncertainty, we exclude each GCM in turn (Fig.~S5), train five CNN realizations on the remaining seven GCMs, and apply them to 20 members of the excluded model. Each member's $\dot{R}$ error is its simulated trend minus the mean of the five predictions. We evaluate errors over 1990-2014, the final 25 years of historical training data, to match the observed trend length.

We combine the leave-one-out errors with the spread across temperature reconstructions and CNN realizations using 10,000 Monte Carlo samples. For each sample, we select $\dot{R}$ from one CNN realization and one temperature reconstruction, then add a signed trend error from one member of an excluded GCM, weighting GCMs equally. A nonzero mean error therefore shifts the sampled distribution relative to the all-GCM central estimate. We assume that errors in transferring the relationship between temperature patterns and $R$ to an excluded model represent those incurred when applying the all-GCM CNN to observations.

For $\dot{N}$ and $\dot{I}$, we estimate uncertainty from ordinary least squares regression. We account for autocorrelation using an effective sample size following \cite{Loeb22}. We draw $\dot{N}$ and $\dot{I}$ independently from $t$-distributions given their standard error and effective degrees of freedom, and combine them with the Monte Carlo sampled $\dot{R}$ to calculate $\dot{F}$ and $\dot{A}$. We report the 5th and 95th percentiles of the resulting distributions as uncertainty intervals. We use the uncorrected all-GCM $\dot{R}$ estimate.

Although we train separate CNNs for each component, $\dot{R}_{\rm SW}$ and $\dot{R}_{\rm LW}$ sum to net $\dot{R}$ within $\pm 0.02\, {\rm W m^{-2}/dec}$, indicating that the trends are internally consistent.

\section{Attribution of the recent increase in Earth's energy imbalance}

\begin{figure*}
    \centering
    \includegraphics[width=\linewidth]{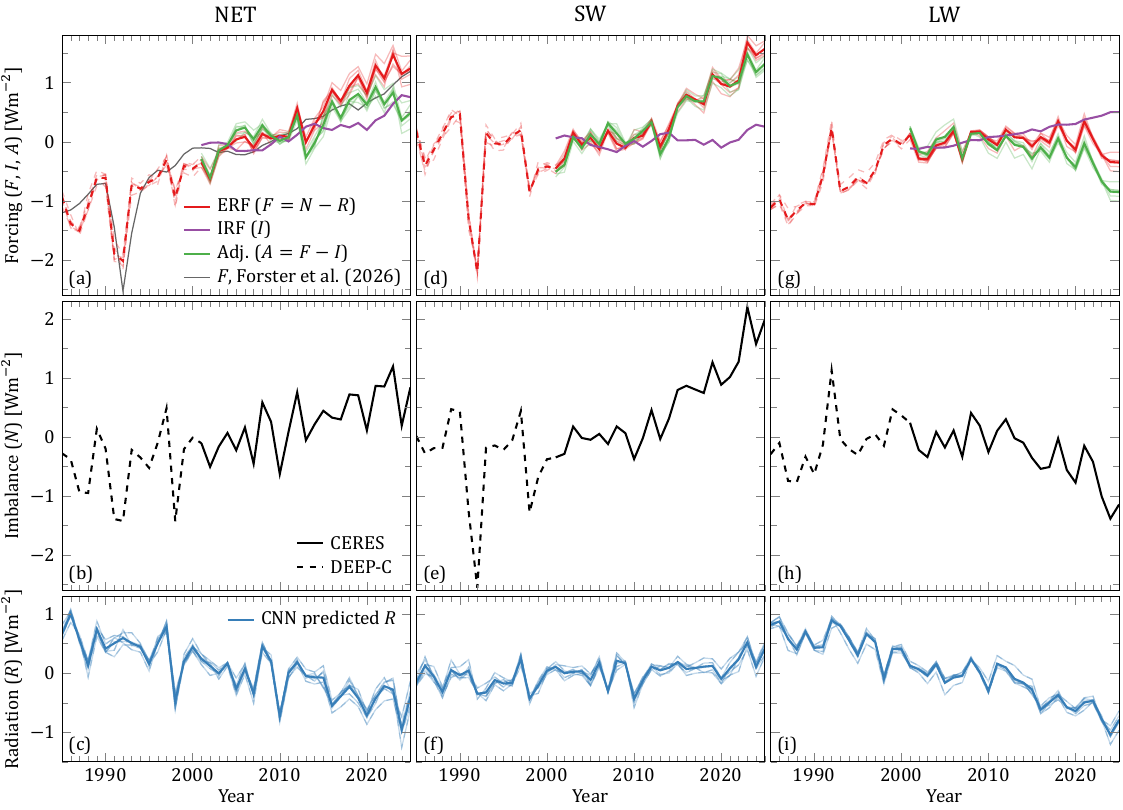}
    \caption{
        Global mean timeseries of the
        radiative response to surface temperature change ($R$ predicted by the CNN from six temperature reconstructions, blue),
        radiative imbalance [$N$, from CERES-EBAF \citep{Loeb18} and DEEP-C \citep{Allan14}, black],
        effective radiative forcing (ERF, $F=N-R$, red), 
        instantaneous radiative forcing [IRF, from partial radiative perturbation calculations \citep{Loeb25}, purple],  and
        radiative adjustments ($A=F-I$, green). Fluxes are anomalies relative to 2001-2014. Columns show net, shortwave (SW), and longwave (LW) components from left to right. Thin lines show estimates from individual reconstructions and thick lines their mean. Gray shows the net ERF estimate of \cite{Forster26}. All panels share a y-axis scale.
    }
    \label{FNR_timeseries_GM_forced}
\end{figure*}

\subsection{Global mean}

\begin{figure*}
    \centering
    \includegraphics[width=\linewidth]{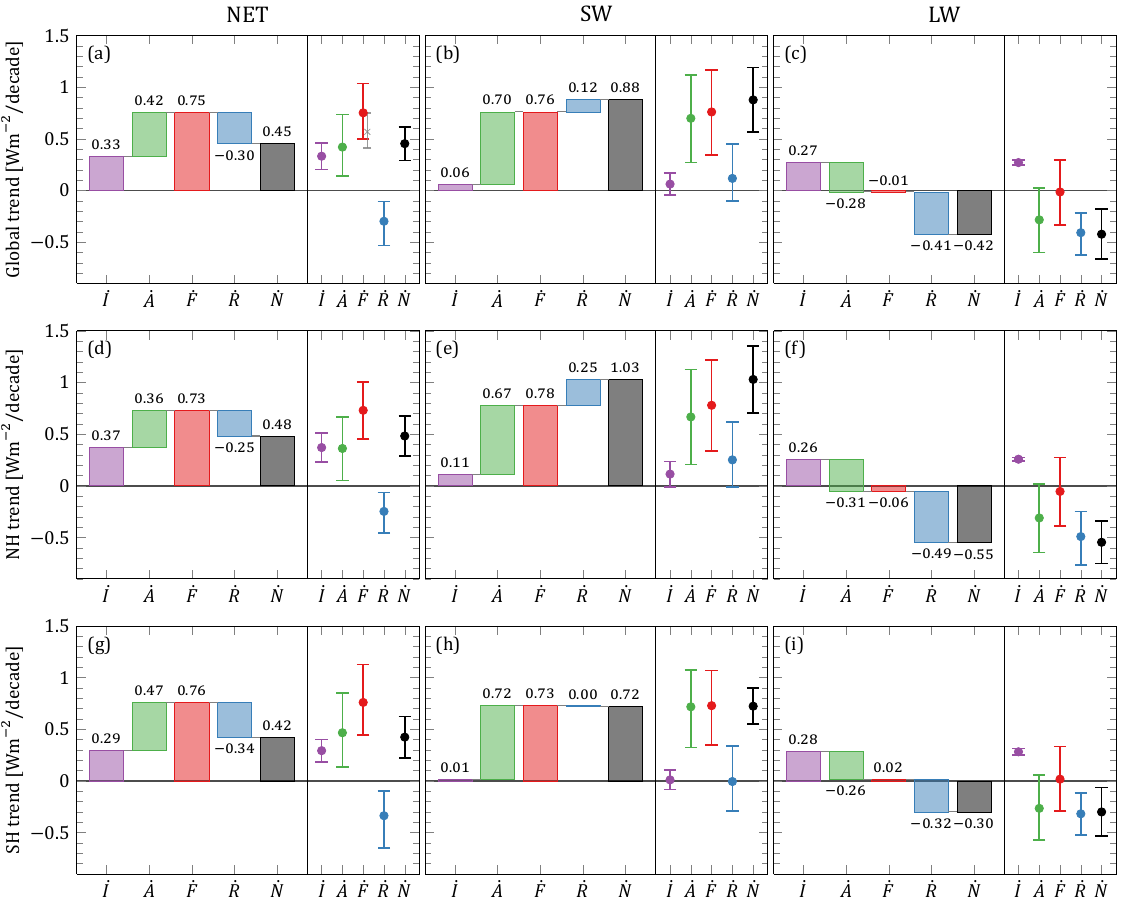}
    \caption{
        Radiative trends over 2001-2025. Rows show global, Northern Hemisphere, and Southern Hemisphere means from top to bottom. Columns show net, shortwave (SW), and longwave (LW) components from left to right. Left-hand bars show how the components add up ($\dot{F} = \dot{I} + \dot{A}$ and $\dot{N} = \dot{F} + \dot{R}$). Bar labels give central estimates. Points on the right show these trends with 5th--95th percentile uncertainty intervals. Gray shows the net ERF estimate of \cite{Forster26}.
    }
    \label{FNR_trends_all_forced}
\end{figure*}

Global mean net EEI ($N$) increased over 1985-2025 (Fig.~\ref{FNR_timeseries_GM_forced}b). Over this period, ERF ($F$) increased (Fig.~\ref{FNR_timeseries_GM_forced}a), while the radiative response to surface warming ($R$) decreased to partly offset the increased forcing (Fig.~\ref{FNR_timeseries_GM_forced}c). Figure~\ref{FNR_trends_all_forced} summarizes the trends over 2001-2025, when we can also separate ERF into IRF ($I$) and adjustments ($A$). IRF and adjustments contributed $0.33\,[0.20,0.46]\,{\rm Wm^{-2}/dec}$ and $0.42\,[0.14,0.73]\,{\rm Wm^{-2}/dec}$ to the net ERF trend of $0.75\,[0.50,1.04]\,{\rm Wm^{-2}/dec}$ (Fig.~\ref{FNR_trends_all_forced}a). \cite{Forster26} estimate a lower ensemble-mean $\dot{F}$ ($0.57\,[0.41,0.75]\,{\rm Wm^{-2}/dec}$) than our estimate (Fig.~\ref{FNR_timeseries_GM_forced}a, Fig.~\ref{FNR_trends_all_forced}a), possibly because they underestimate ERF from aerosol-cloud interactions \citep{Yuan26b}, although the 5-95\% intervals overlap.

The SW radiation absorbed by Earth increased over 2001-2025 (Fig.~\ref{FNR_timeseries_GM_forced}e), driving the positive trend in global EEI. This increase is particularly apparent after 2010, when SW ERF also rose (Fig.~\ref{FNR_timeseries_GM_forced}d). The large negative peak in $F_{\rm SW}$ in 1991-1992 indicates negative forcing from the Pinatubo eruption \citep{Minnis93, Stenchikov09}. Over the entire period, $R_{\rm SW}$ changed comparatively little (Fig.~\ref{FNR_timeseries_GM_forced}f). Over 2001-2025, despite an $\dot{I}_{\rm SW}$ indistinguishable from zero, $\dot{F}_{\rm SW}$ is large and positive due to a strong $\dot{A}_{\rm SW}$ (Fig.~\ref{FNR_trends_all_forced}b). This is consistent with a strong ERF due to aerosol-cloud interactions \citep[e.g.,][]{Yuan26,Zelinka26}, although our $A_{\rm SW}$ estimate also includes adjustments to other forcing agents, such as greenhouse gases. Shortwave feedbacks contribute to a positive $\dot{R}_{\rm SW}$, but the trend is not significant at the 90\% confidence level.

The LW radiation indicates a reversed trend over the last 40 years (Fig.~\ref{FNR_timeseries_GM_forced}h, all fluxes defined as positive downward). DEEP-C gives a positive $\dot{N}_{\rm LW}$ for 1985-2000 ($0.49 \pm 0.41\,{\rm Wm^{-2}/dec}$), whereas CERES gives a negative trend for 2001-2025 ($-0.42 \pm 0.24\,{\rm Wm^{-2}/dec}$). This sign change is expected with increasing greenhouse gases \citep[][who define LW flux as positive upward]{Donohoe14}, when the planet has warmed enough to balance the increased radiative forcing through a negative radiative response (largely driven by the Planck response, reflected here as a negative $\dot{R}_{\rm LW}$ in Fig.~\ref{FNR_timeseries_GM_forced}i). However, the change in datasets and greater uncertainty in the pre-CERES reconstruction limit what we can infer about the timing of this sign change \citep{Liu20}. Over 2001-2025, the observed $\dot{N}_{\rm LW}$ closely matches our $\dot{R}_{\rm LW}$, giving a near-zero $\dot{F}_{\rm LW}=\dot{N}_{\rm LW}-\dot{R}_{\rm LW}$ (Fig.~\ref{FNR_trends_all_forced}c,f,i). The inferred negative $\dot{A}_{\rm LW}$ therefore nearly offsets the positive $\dot{I}_{\rm LW}$ (Fig.~\ref{FNR_timeseries_GM_forced}g). The negative $\dot{A}_{\rm LW}$ suggests that tropospheric and cloud adjustments overcome the expected positive $\dot{A}_{\rm LW}$ from stratospheric cooling, but we cannot rule out a positive trend at the 90\% confidence level. Both feedbacks and adjustments thus contribute to the negative LW trend, partly balancing the positive $\dot{N}_{\rm SW}$.

\subsection{Hemispheric differences}

Satellite observations have long shown that the two hemispheres reflect nearly equal amounts of sunlight on average \citep{VonderHaar71,Voigt13}. Over 2001-2025, net EEI increased at similar rates in the two hemispheres (Fig.~\ref{FNR_trends_all_forced}d,g), but absorbed SW radiation increased more in the NH than in the SH (Fig.~\ref{FNR_trends_all_forced}e,h, Fig.~S4), leading to a departure from albedo symmetry \citep{Loeb25}. We ask how much of this trend in hemispheric albedo difference comes from forcing and how much from the radiative response to warming. 

The NH minus SH difference in $\dot{I}_{\rm SW}$ is $0.10\,[0.05,0.15]\,{\rm Wm^{-2}/dec}$ \citep{Loeb25}, consistent with declining aerosol loading in the NH and increases in the SH \citep{Park25}, including increased sea spray over the Southern Ocean \citep{Singer26}. The hemispheric difference in $\dot{R}_{\rm SW}$ has a larger central estimate of $0.26\,[-0.02,0.53]\,{\rm Wm^{-2}/dec}$. We hypothesize that changes in Northeast Pacific low clouds contribute to this difference, given their role in the more positive SW feedback over the past 30 years \citep{Goessling25,VanLoon26}.

In the LW, stronger NH warming leads to a more negative $\dot{R}_{\rm LW}$ in the NH than in the SH (Fig.~\ref{FNR_trends_all_forced}f,i). LW IRF also increased slightly less in the NH. Both terms contribute to the larger decrease in LW radiation in the NH, which offsets much of the hemispheric difference in absorbed SW.

\section{Observed versus simulated trends in Earth's energy imbalance}

Coupled GCMs underestimate the recent increase in EEI \citep{Raghuraman21,Schmidt23,Olonscheck24,Myhre25}. Atmosphere-only general circulation models (AGCMs) driven by observed SST and sea-ice (\emph{amip-hist}) agree better with observations but tend to have offsetting SW and LW biases \citep{Hodnebrog24}. GCMs may underestimate ERF, misrepresent the radiative response to warming, or both. In coupled GCMs, surface warming patterns and ocean heat uptake can also contribute. To explain differences in $\dot{N}$, we compare observation-based $\dot{F}$ and $\dot{R}$ with estimates from coupled GCMs and AGCMs. We use 2001-2019 instead of 2001-2025 to match the availability of model output.

\begin{figure*}
    \centering
    \includegraphics{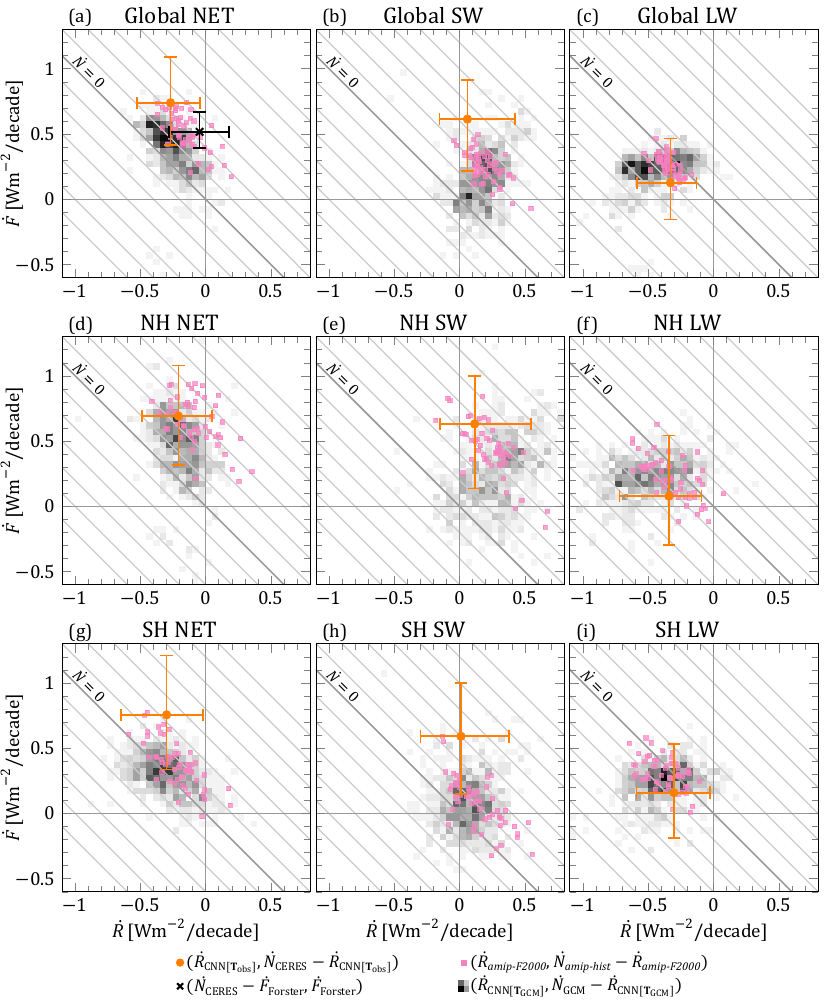}
    \caption{
        Trends in effective radiative forcing (ERF, $\dot{F}$) versus the radiative response to warming ($\dot{R}$) over 2001-2019. Rows show global, Northern Hemisphere (NH), and Southern Hemisphere (SH) means from top to bottom. Columns show net, shortwave (SW), and longwave (LW) components from left to right. Diagonal lines indicate $\dot{N} = \dot{F} + \dot{R}$, in increments of $0.2~{\rm Wm^{-2}/decade}$.
        Orange dot with 5-95\% error bars shows our CNN-based observational estimate. 
        Gray shading is a histogram of coupled CMIP6 models (historical + scenarios, Table~S3), by applying the CNN framework to the model's ${\bf T}$ and $\dot{N}$. 
        Pink squares are direct output from five AGCMs' $\dot{N}_\textit{amip-hist}$ and $\dot{R}_\textit{amip-fixed-forcing}$ \citep{Hodnebrog24}. 
        Black cross is $\dot{F}_{\rm Forster}$ combined with $\dot{N}_{\rm CERES}$.
    }
    \label{FvsR}
\end{figure*}

We apply the CNN framework to output from CMIP6 coupled GCMs to separate ERF from the radiative response to warming. We combine 2001-2014 historical simulations with four scenarios for 2015-2019 (SSP1-2.6, SSP2-4.5, SSP3-7.0, and SSP5-8.5; Table~S3), pooling scenarios because their forcing differs little over this period. The same CNNs predict $R$ from each GCM's ${\bf T}$. We combine this prediction with the GCM's $N$ to obtain $F = N - R$ (Fig.~\ref{FvsR}, shading). This attributes modeled $\dot{N}$ to $\dot{F}$ and $\dot{R}$ using each GCM's internally generated historical temperature patterns.

Coupled GCMs generally failed to reproduce the observed pattern of SST change over 1979-2020 \citep{Wills22}, which favored a strongly stabilizing global radiative feedback \citep{Andrews22}. Since 2014, the observed warming pattern has more closely resembled that simulated by coupled GCMs, contributing to a less stabilizing global radiative feedback \citep{VanLoon26,Cooper26pattern}. For 2001--2019, coupled GCMs span our observation-based estimate of global net $\dot{R}$ (Fig.~\ref{FvsR}a, $x$-axis). However, the models generally underestimate $\dot{F}$ ($y$-axis), resulting in a smaller $\dot{N}$ than observed by CERES (diagonals). Most of this discrepancy reflects an underestimation of $\dot{F}_{\rm SW}$, partly offset by an overestimation of $\dot{F}_{\rm LW}$ (Fig.~\ref{FvsR}b,c). Although the spread among members is large, the modeled $\dot{R}_{\rm SW}$ and $\dot{R}_{\rm LW}$ also span the observation-based estimates. This suggests that coupled GCMs miss or underestimate some sources of SW forcing.

Underestimation of $\dot{F}$ is also visible in atmosphere-only experiments prescribed with observed SST and sea-ice (Fig.~\ref{FvsR}, pink). We use direct output from five AGCMs for $N_\textit{amip-hist}$ and $R_\textit{amip-fixed-forcing}$ \citep[][$F$ is inferred from $N_\textit{amip-hist}-R_\textit{amip-fixed-forcing}$]{Hodnebrog24}. These simulations use updated aerosol emissions for 2001-2019, while other forcing agents follow CMIP6 historical and SSP2-4.5 datasets. The modeled $\dot{N}$ reproduce $\dot{N}_{\rm CERES}$ despite compensating SW and LW biases. The biases are mainly due to $\dot{F}$, reinforcing the hypothesis that climate models miss or misrepresent historical forcing.

Hemispheric trends highlight the discrepancy between observations and simulations. Despite the wide range of modeled and inferred NH trends, both coupled GCMs and AGCMs span the observed $\dot{R}^{\rm (NH)}$ and $\dot{F}^{\rm (NH)}$. In the SH, models systematically underestimate $\dot{F}^{\rm (SH)}$, especially its SW component, which is near-zero in models and significantly positive in our observation-based estimate.

\section{Discussion and Conclusions}

We find that the increase in ERF during 2001-2025 occurred almost entirely in SW radiation, despite a predominantly LW increase in IRF. The inferred $\dot{A}_{\rm SW} = 0.70\,[0.27,1.12]\,{\rm Wm^{-2}/dec}$ accounts for most of the increased SW absorption, while the LW radiative response to surface warming offsets part of the net forcing increase. In the LW, the central estimates indicate that adjustments approximately cancel the positive IRF trend. Separating these contributions reveals substantial compensation hidden in the net energy budget.

Our framework constrains the combined radiative effect of adjustments but does not identify the responsible forcing agents or physical processes. Because the IRF estimate excludes aerosol-cloud interactions, their radiative effects contribute to $A$, together with adjustments to greenhouse gases and other forcing agents. Observational estimates of the aerosol-cloud contribution to recent EEI trends are very uncertain and differ substantially \citep[e.g.,][]{Park25,Ceppi26,Yuan26,Zelinka26}. Our positive SW adjustment trend is consistent with an increasing aerosol-cloud contribution to ERF, but cannot establish its magnitude separately.

In the LW, our central estimates suggest that adjustments have largely offset the increased IRF. Stratospheric cooling in response to increasing CO$_2$ produces a positive LW adjustment, whereas tropospheric warming and some cloud adjustments can increase outgoing LW radiation and contribute negatively to $\dot{A}_{\rm LW}$ \citep{Smith18}. Our $\dot{A}_{\rm LW} < 0$ suggests that negative contributions outweigh the positive stratospheric contribution, although its 90\% uncertainty interval includes zero. One possible explanation is the slowdown of lower stratospheric cooling since 2000 due to ozone recovery \citep[][]{Santer26}, while tropospheric warming and cloud adjustments have continued to increase outgoing LW radiation. However, the middle and upper stratosphere have continued to cool, and we cannot determine how much these changes contribute to $\dot{A}_{\rm LW}$. Alternatively, if the CNN underestimates the magnitude of the negative $\dot{R}_{\rm LW}$, the inferred $\dot{A}_{\rm LW}$ and $\dot{F}_{\rm LW}$ would be biased low. Separating the temperature and cloud adjustment contributions would help explain the near-zero LW ERF trend.

We estimate similar SW ERF trends in the NH and SH during 2001-2019, whereas AGCMs simulate a smaller increase in the SH than in the NH (Fig.~\ref{FvsR}). Much of this hemispheric contrast is already apparent in $N_{\rm SW}$. Averaged across the five AGCMs, the simulated trend falls below CERES by $0.37\,[0.10,0.63]\,{\rm Wm^{-2}/dec}$ in the SH and by only $0.05\,[-0.12,0.21]\,{\rm Wm^{-2}/dec}$ in the NH, indicating that AGCMs overestimate the trend in Earth's hemispheric albedo difference \citep[Fig.~\ref{FvsR}e,h;][]{Rugenstein23a}. Here, we attribute this discrepancy to an underestimation of $\dot{F}_{\rm SW}^{\rm (SH)}$ in AGCMs. \cite{Hodnebrog24} found that the same AGCMs simulated the wrong sign of the clear-sky SW trend south of 30${}^{\circ}$S and suggested that changes in Southern Ocean surface albedo could contribute to the discrepancy. Over the Southern Ocean, sea-ice loss increases SW absorption, while wind-driven sea spray increases reflection \citep{Singer26}. If our $\dot{R}_{\rm SW}^{\rm (SH)}$ underestimates the increased SW absorption associated with sea-ice loss, the inferred $\dot{F}_{\rm SW}^{\rm (SH)}$ could be biased high. Extending the CNN framework to include sea-ice explicitly could help diagnose these differences.

Separating modeled $\dot{N}$ into $\dot{F}$ and $\dot{R}$ reveals biases in coupled GCMs. Across the surface warming patterns simulated over 2001--2019, coupled GCMs span our observation-based estimate of global net $\dot{R}$. The coupled-model range also includes AGCM estimates of $\dot{R}$ (Fig.~\ref{FvsR}). Still, climate models underestimate $\dot{N}$ relative to CERES \citep[][]{Olonscheck24}, even when prescribing observed SST and sea-ice \citep[][]{Hodnebrog24}. Assuming AGCMs or the CNN accurately represent the radiative response to surface temperature patterns, models underestimate $\dot{N}$ because they underestimate $\dot{F}$. Combining CERES $\dot{N}$ with $\dot{R}$ from the CNN or fixed-forcing AMIP experiments gives a larger $\dot{F}$ than either coupled GCMs or AGCMs predict. This underestimation could also affect $\dot{F}$ estimated by \cite{Forster26}, whose forcing reconstruction relies partly on model-derived relationships between forcing agents and their radiative effects. Underestimated ERF trends could reflect missing forcing agents or a misrepresentation of their radiative effects. Updated historical emissions might clarify this discrepancy \citep{Schmidt23,Durack25}, although results from one AGCM suggest the global bias persists with CMIP7 forcing datasets \citep{Fan26}.

We only rely on GCMs to correctly simulate the relationship between surface temperature patterns and radiative response. We do not assume that GCMs correctly simulate the observed climate, including the magnitude of $\dot{N}$ or the spatial pattern of ${\bf T}$. Training on multiple GCMs reduces the risk of inheriting any single model's bias, but all GCMs could share a bias that would propagate into our estimates of $\dot{R}$, $\dot{F}$, and $\dot{A}$. For example, a shared bias in how marine low clouds respond to SST patterns \citep{Ceppi24} could affect our estimates of $\dot{R}_{\rm SW}$ in each hemisphere.  Our uncertainty intervals include spread across temperature reconstructions and CNN initializations, out-of-distribution prediction errors for $\dot{R}$, and autocorrelation-adjusted regression uncertainty in $\dot{N}$ and $\dot{I}$. They thus account for both scatter and systematic prediction errors when applying the CNN to observations. Training on internal variability alone shifts our central estimates of $\dot{R}$, $\dot{F}$, and $\dot{A}$, but the uncertainty intervals broadly overlap (Figs~S1-S3), supporting the same conclusions. The CNNs learn the radiative response to warming across many simulations, limiting the influence of atmospheric noise on our estimate of $R$. Applying them to gridded land and ocean temperature reconstructions lets us extend our 1985-2025 estimates as new observations become available.

We use CERES-EBAF as the observational reference for $N$. Ocean heat uptake estimates support the increase in net EEI, although their trends vary across products and they do not provide independent validation of the SW and LW components \citep{Loeb21,Hakuba24}. Systematic errors in CERES trends would propagate into both ERF and adjustments, while errors in the PRP-derived IRF would affect the adjustment estimate. Measurement uncertainty in CERES trends is expected to be small \citep{Loeb25}. Since the CNN constrains only $R$, we could test our conclusions using other observational estimates of $N$. However, only CERES-EBAF provides a long-term, spatially complete record of SW and LW fluxes, highlighting the importance of maintaining and extending the CERES record.

Understanding how EEI will evolve requires identifying the processes driving recent changes in both ERF and the radiative response to surface warming. Our estimates provide observation-based constraints for targeted experiments to separate these contributions. These experiments should target the mechanisms driving global and local SW and LW changes to help distinguish errors in prescribed forcing agents from errors in their simulated radiative effects. Linking these processes to the observed energy budget is necessary to assess whether the recent ERF increase is likely to persist and whether climate models can reliably project its contribution to future warming.

%
%

\section*{Acknowledgments}
We acknowledge the World Climate Research Programme, which, through its Working Group on Coupled Modeling, coordinated and promoted CMIP6. We thank the climate modeling groups for producing and making available their model output, the Earth System Grid Federation (ESGF) for archiving the data and providing access, and the multiple funding agencies who support CMIP6 and ESGF. CMIP6 model output is available through the ESGF (\url{https://esgf-node.ornl.gov/}). We thank the CESM Climate Variability and Change Working Group for the CESM2 fixed-SST simulations, which are available on NCAR's Casper system or by request from the working group. Near-surface temperature reconstructions are available through \cite{ERA5DATA,MERRA2DATA,JRA3QDATA,NOAAGlobalTemp,DCENTdata,Morice21} and top-of-atmosphere fluxes from \cite{DEEPCdata,CERESEBAF42}.

SVL and MR were supported, in part, by the National Science Foundation (NSF) under Grants 2233673 and 2530919. SVL and MR thank Elizabeth A. Barnes for discussions. Generative AI was used to assist with software development and text clarity, but all research conceptualization, design, analysis, interpretation, and conclusions are original to the authors, who take full responsibility for the content's accuracy and academic integrity. We acknowledge OpenAI for providing complimentary access to its AI tools through the ChatGPT for Academic Researchers program.

\clearpage
\onecolumn
\section*{Supporting Information}
\setcounter{figure}{0}
\setcounter{table}{0}
\renewcommand{\figurename}{{\bf SI Fig.}}
\renewcommand{\tablename}{{\bf SI Table}}
\renewcommand{\thefigure}{{\bf S\arabic{figure}}}
\renewcommand{\thetable}{{\bf S\arabic{table}}}

\noindent\textbf{Contents of this file}
\begin{enumerate}
\item Figures S1--S5
\item Tables S1--S5
\end{enumerate}

\clearpage
\begin{figure}
    \centering
    \includegraphics[width=\linewidth]{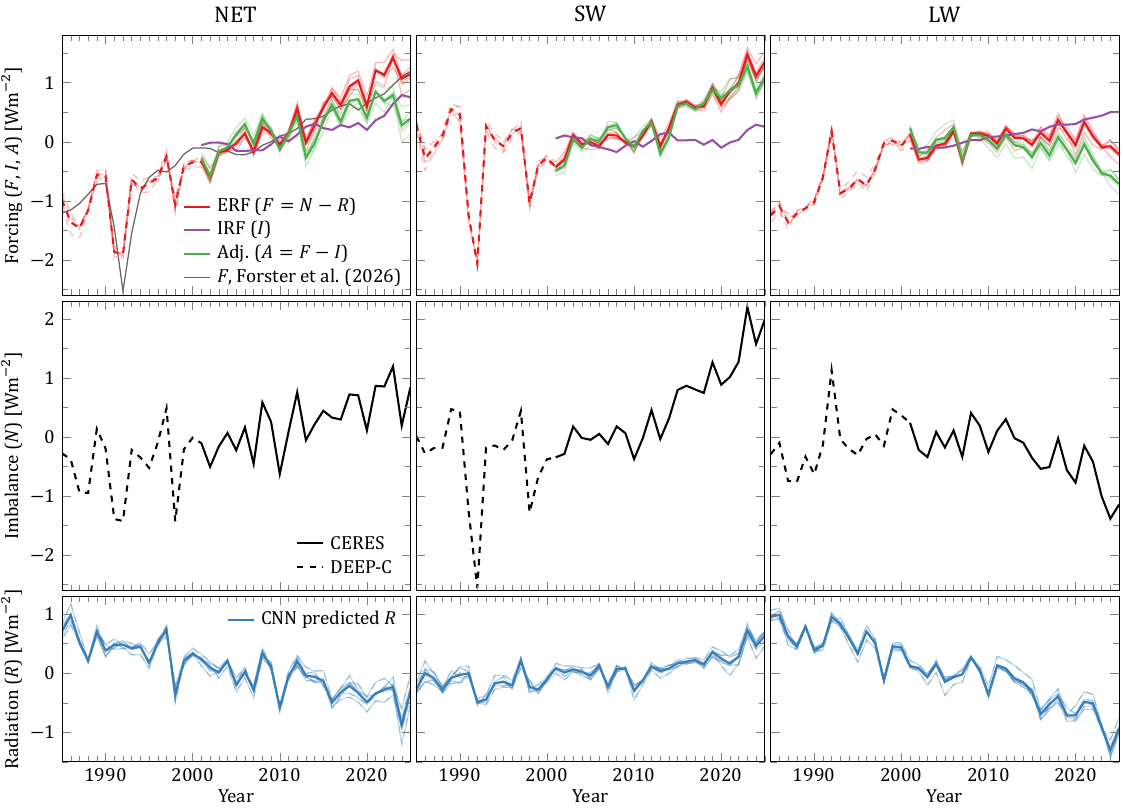}
    \caption{As Fig.~1 in the main text, but using the CNN trained on the internal variability of coupled models.}
    \label{FNR_timeseries_GM_IV}
\end{figure}

\clearpage
\begin{figure}
    \centering
    \includegraphics[width=\linewidth]{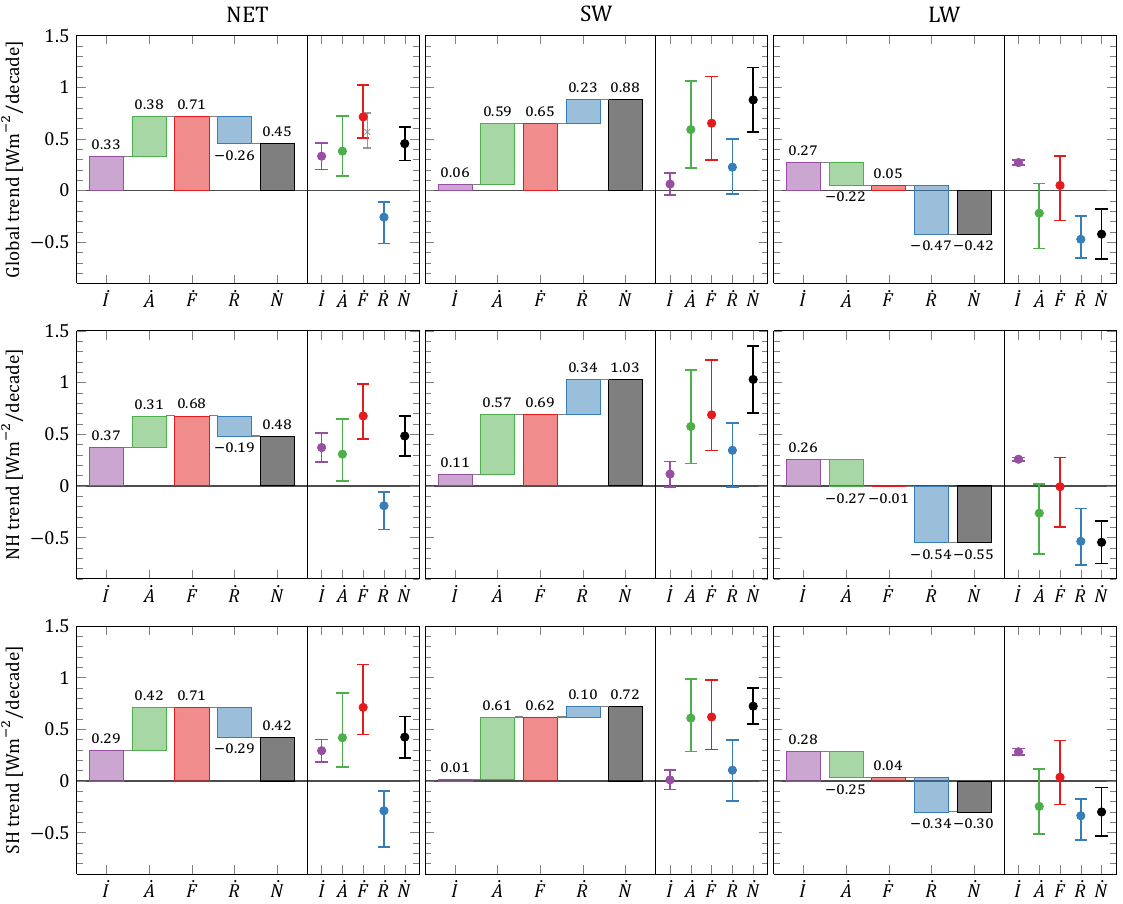}
    \caption{As Fig.~2 in the main text, but using the CNN trained on the internal variability of coupled models.}
    \label{FNR_trends_all_IV}
\end{figure}

\clearpage
\begin{figure}
    \centering
    \includegraphics{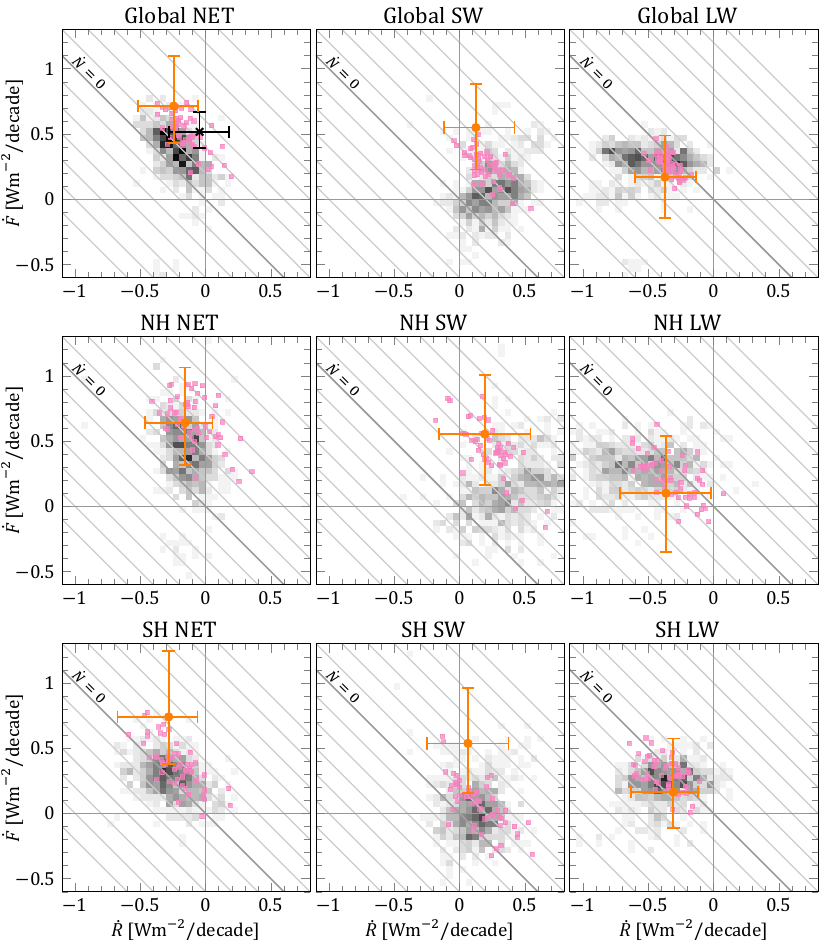}
    \caption{As Fig.~3 in the main text, but using the CNN trained on the internal variability of coupled models.}
    \label{FvsR_trends_scatter_GCMs_IV}
\end{figure}

\clearpage
\begin{figure}
    \centering
    \includegraphics[width=\linewidth]{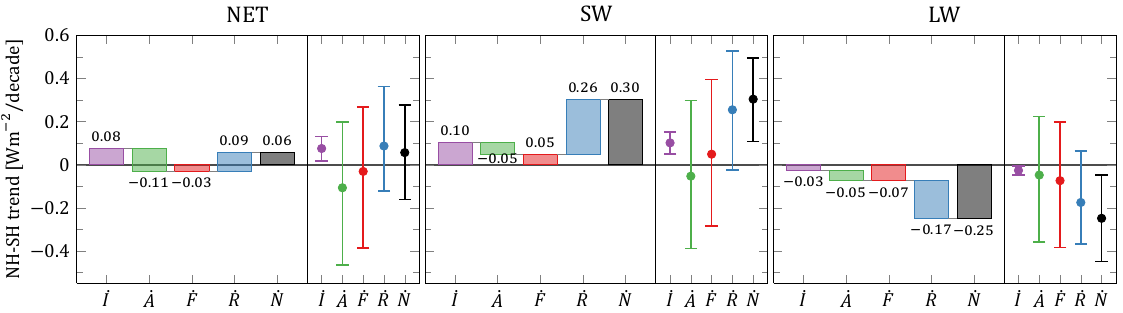}
    \caption{
        As Fig.~2 in the main text, but showing trends of hemispheric differences [northern hemisphere (NH) minus southern hemisphere (SH)] of radiative components over the period 2001-2025, using the CNN trained on forced coupled model simulations. 
    }
    \label{FNR_trends_AS_forced}
\end{figure}

\clearpage
\begin{figure}
    \centering
    \includegraphics[width=\linewidth]{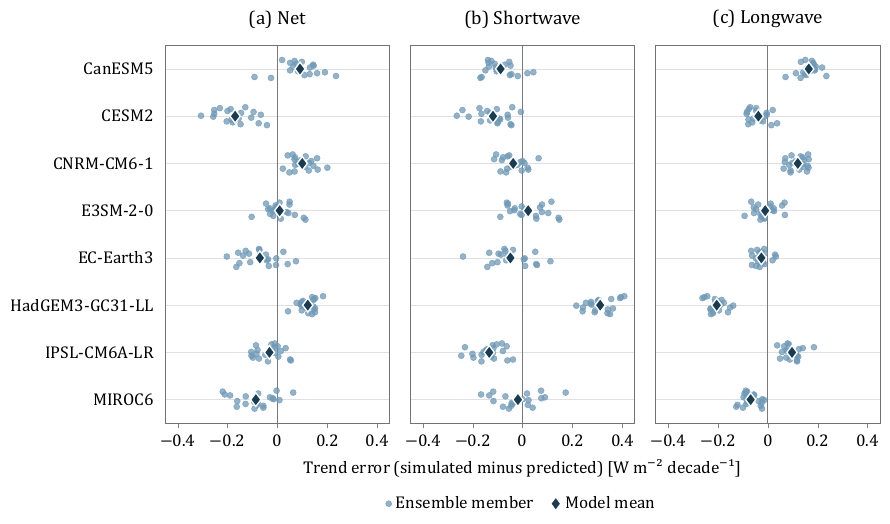}
    \caption{Errors in 1990--2014 trends in the global radiative response to surface temperature change ($R$) for (a) net, (b) shortwave, and (c) longwave radiation. We trained separate CNNs for each component on seven models, withholding the model named in each row. Each circle shows the simulated trend in one member of the held-out model minus the mean trend predicted by five CNN realizations. The diamond is the mean error across the 20 members.}
    \label{fig:heldout-R-trends}
\end{figure}

\clearpage
\begin{table}[p]
    \centering
    \def\draftskip{11pt}
    \caption{Coupled ensembles used for CNN training, validation, and testing, and the forcing estimates used to construct radiative response targets. }
    \label{tab:training-models}
    \modeltablefont
    \setlength{\tabcolsep}{3pt}
    \renewcommand{\arraystretch}{1.08}
    \begin{tabular}{L{99pt} L{85pt} L{52pt} L{63pt} L{135pt}}
        \toprule
        Model & Simulation & Members${}^{a}$ & Period & Reference \\
        \midrule
        CanESM5 & historical & 20 (25) & 1851--2014 & \cite{ModelSwart19} \\
                & piClim-histall & 3 & 1851--2014 &  \\
        CESM2${}^{b}$ & historical & 20 (50) & 1851--2014 & \cite{ModelDanabasoglu20,ModelRodgers21} \\
                      & piClim-histall & 3 & 1851--2014 &  \\
        CNRM-CM6-1 & historical & 20 (29) & 1851--2014 & \cite{ModelVoldoire19} \\
                   & piClim-histall & 1 & 1851--2014 &  \\
        E3SMv2 & historical & 20 (20) & 1851--2014 & \cite{ModelGolaz22,ModelFasullo24} \\
               & piClim-histall & 3 & 1851--2014 &  \\
        EC-Earth3 & historical & 20 (23) & 1851--2014 & \cite{ModelDoscher22} \\
                  & piClim-histall & 1 & 1851--2014 &  \\
        HadGEM3-GC31-LL & historical & 20 (50) & 1851--2014 & \cite{ModelKuhlbrodt18} \\
                        & piClim-histall & 3 & 1851--2014 &  \\
        IPSL-CM6A-LR & historical & 20 (31) & 1851--2014 & \cite{ModelBoucher20} \\
                     & piClim-histall & 3 & 1851--2014 &  \\
        MIROC6 & historical & 20 (50) & 1851--2014 & \cite{ModelTatebe19} \\
               & piClim-histall & 3 & 1851--2014 &  \\
        \bottomrule
    \end{tabular}
    \par\vspace{5pt}
    \begin{minipage}{\textwidth}
        \modeltablenotes
        ${}^{a}$For each coupled model and CNN initialization, the 20 selected members are split into 14 training, 3 validation, and 3 test members. Parentheses give the full ensemble used for preprocessing: ensemble-mean removal for internal-variability training and climatology calculation. \\[3pt]
        ${}^{b}$For CESM2, we use the 50 LENS2 members with smoothed biomass-burning emissions and three fixed-SST simulations with the same emissions \citep{ModelNCARRFMIP}.
    \end{minipage}
\end{table}

\clearpage
\begin{table}[p]
    \centering
    \def\draftskip{11pt}
    \caption{Atmosphere-only simulations used for model comparisons of the 2001--2019 trend in Fig.~3 in the main text; the CNN was not trained on these simulations. The amip-hist simulations provide $N$ and its components, the amip-Fxxxx simulations provide $R$ and its components (with xxxx indicating the year of the fixed forcing), and their difference estimates $F = N - R$.}
    \label{tab:atmosphere-models}
    \modeltablefont
    \setlength{\tabcolsep}{3pt}
    \renewcommand{\arraystretch}{1.15}
    \begin{tabular}{L{98pt} L{112pt} L{40pt} L{66pt} L{120pt}}
        \toprule
        Model & Simulation & Members & Period & Reference \\
        \midrule
        CESM2-CAM6 & amip-hist & 20 & 2000--2019 & \cite{ModelDanabasoglu20} \\
          & amip-F2000 & 20 & 2000--2019 & \cite{Hodnebrog24}\\
        ICON-HAM & amip-hist & 4 & 2000--2019 & \cite{ModelSalzmann22} \\
          & amip-F2000 & 4 & 2000--2019 & \cite{Hodnebrog24}\\
        NorESM2-LM & amip-hist & 6 & 2000--2019 & \cite{ModelSeland20} \\
          & amip-F2000 & 6 & 2000--2019 & \cite{Hodnebrog24}\\
        HadGEM3-GC31-LL & amip-hist & 3 & 2001--2020 & \cite{ModelKuhlbrodt18} \\
          & amip-F1850 & 3 & 2001--2020 & \cite{Hodnebrog24}\\
        GFDL-AM4 & amip-hist & 20 & 2001--2020 & \cite{ModelZhao18} \\
          & amip-F2014 & 20 & 2001--2020 & \cite{Raghuraman21}\\
        \bottomrule
    \end{tabular}
\end{table}

\clearpage
\begin{table}[p]
    \centering
    \def\draftskip{10.5pt}
    \caption{Additional coupled CMIP6 simulations used for inference. Each member count refers to a historical simulation joined to the indicated SSP scenario. SSP scenarios were not used during training, but there is some overlap with models used for CNN training (historical simulations only, indicated with $\dagger$, Table~\ref{tab:training-models}).}
    \label{tab:coupled-inference}
    \modeltablefont
    \setlength{\tabcolsep}{3pt}
    \renewcommand{\arraystretch}{1.03}
    \begin{tabular}{L{100pt} C{60pt} C{25pt} C{25pt} C{25pt} C{25pt} L{140pt}}
        \toprule
        Model & Period & \multicolumn{4}{c}{Historical + SSP (members)} & Reference \\
        \cmidrule(lr){3-6}
          & & 1-2.6 & 2-4.5 & 3-7.0 & 5-8.5 & \\
        \midrule
    ACCESS-CM2 & 2001--2019 & 3 & 3 & 3 & 3 & \cite{ModelBi20} \\
    ACCESS-ESM1-5 & 2001--2019 & 10 & 11 & 10 & 10 & \cite{ModelZiehn20} \\
    AWI-CM-1-1-MR & 2001--2019 & 1 & 1 & 5 & 1 & \cite{ModelSemmler20} \\
    BCC-CSM2-MR & 2001--2019 & 1 & 1 & 1 & 1 & \cite{ModelWu19} \\
    CAMS-CSM1-0 & 2001--2019 & 2 & 2 & 2 & 2 & \cite{ModelRong18} \\
    ${}^\dagger$CanESM5 & 2001--2019 & 50 & 50 & 50 & 50 & \cite{ModelSwart19} \\
    CanESM5-CanOE & 2001--2019 & 3 & 3 & 3 & 3 & \cite{ModelChristian22} \\
    CAS-ESM2-0 & 2001--2019 & 2 & 2 & 2 & 2 & \cite{ModelZhang20} \\
    ${}^\dagger$CESM2 & 2001--2019 & 3 & 3 & 2 & 3 & \cite{ModelDanabasoglu20} \\
    CESM2-WACCM & 2001--2019 & 1 & 2 & 1 & 1 & \cite{ModelGettelman19} \\
    CIESM & 2001--2019 & 1 & 1 & --- & --- & \cite{ModelLin20} \\
    CMCC-CM2-SR5 & 2001--2019 & 1 & 1 & 1 & 1 & \cite{ModelCherchi19} \\
    CMCC-ESM2 & 2001--2019 & 1 & 1 & 1 & 1 & \cite{ModelLovato22} \\
    ${}^\dagger$CNRM-CM6-1 & 2001--2019 & 6 & 6 & 6 & 6 & \cite{ModelVoldoire19} \\
    CNRM-CM6-1-HR & 2001--2019 & 1 & 1 & 1 & 1 & \cite{ModelSaintMartin21} \\
    CNRM-ESM2-1 & 2001--2019 & 5 & 9 & 5 & 5 & \cite{ModelSeferian19} \\
    E3SM-1-1 & 2001--2019 & --- & --- & --- & 1 & \cite{ModelBurrows20} \\
    ${}^\dagger$EC-Earth3 & 2001--2019 & 2 & 2 & 2 & 3 & \cite{ModelDoscher22} \\
    EC-Earth3-AerChem & 2001--2019 & --- & --- & 1 & --- & \cite{ModelvanNoije21} \\
    EC-Earth3-Veg & 2001--2019 & 5 & 5 & 4 & 5 & \cite{ModelDoscher22} \\
    FGOALS-f3-L & 2001--2019 & 1 & 1 & 1 & 1 & \cite{ModelGuo20} \\
    FGOALS-g3 & 2001--2019 & 1 & 1 & 1 & 1 & \cite{ModelLi20} \\
    FIO-ESM-2-0 & 2001--2019 & 3 & 3 & --- & 3 & \cite{ModelBao20} \\
    GFDL-CM4 & 2001--2019 & --- & 1 & --- & 1 & \cite{ModelHeld19} \\
    GFDL-ESM4 & 2001--2019 & 1 & 1 & 1 & 1 & \cite{ModelDunne20} \\
    GISS-E2-1-G & 2001--2019 & 6 & 9 & 5 & 6 & \cite{ModelKelley20} \\
    ${}^\dagger$HadGEM3-GC31-LL & 2001--2019 & 1 & 1 & --- & 4 & \cite{ModelKuhlbrodt18} \\
    HadGEM3-GC31-MM & 2001--2019 & 1 & --- & --- & 4 & \cite{ModelWilliams18} \\
    INM-CM4-8 & 2001--2019 & 1 & 1 & 1 & 1 & \cite{ModelVolodin18} \\
    INM-CM5-0 & 2001--2019 & 1 & 1 & 5 & 1 & \cite{ModelVolodin17} \\
    IPSL-CM5A2-INCA & 2001--2019 & 1 & --- & 1 & --- & \cite{ModelBoucherINCA20} \\
    ${}^\dagger$IPSL-CM6A-LR & 2001--2019 & 6 & 11 & 11 & 6 & \cite{ModelBoucher20} \\
    KACE-1-0-G & 2001--2019 & 1 & 1 & 1 & 1 & \cite{ModelLeeKACE20} \\
    KIOST-ESM & 2001--2019 & --- & 1 & --- & 1 & \cite{ModelPak21} \\
    MIROC-ES2L & 2001--2019 & 1 & 1 & 1 & 1 & \cite{ModelHajima20} \\
    ${}^\dagger$MIROC6 & 2001--2019 & 50 & 3 & 3 & 50 & \cite{ModelTatebe19} \\
    MPI-ESM1-2-HR & 2001--2019 & 2 & 2 & 10 & 2 & \cite{ModelMuller18} \\
    MPI-ESM1-2-LR & 2001--2019 & 10 & 10 & 10 & 10 & \cite{ModelMauritsen19} \\
    MRI-ESM2-0 & 2001--2019 & 1 & 1 & 5 & 2 & \cite{ModelYukimoto19} \\
    NESM3 & 2001--2019 & 2 & 2 & --- & 2 & \cite{ModelCao18} \\
    NorESM2-LM & 2001--2019 & 1 & 3 & 1 & 1 & \cite{ModelSeland20} \\
    NorESM2-MM & 2001--2019 & 1 & 1 & 1 & 1 & \cite{ModelSeland20} \\
    TaiESM1 & 2001--2019 & 1 & 1 & 1 & 1 & \cite{ModelLee20} \\
    UKESM1-0-LL & 2001--2019 & 13 & 13 & 13 & 5 & \cite{ModelSellar19} \\
    \midrule
    Total records & & 204 & 173 & 172 & 205 & \\
        \bottomrule
    \end{tabular}
    \par\vspace{5pt}
    \begin{minipage}{\textwidth}
    \modeltablenotes
    Historical output covers 2001--2014 and SSP output 2015--2019. A dash denotes no included member. Counts are for the model--scenario records actually used, not the total archive size. Scenario branches can share the same historical member and must not be counted as independent historical realizations. CESM2 in this table is the CMIP6 projection ensemble, distinct from the NCAR LENS2 subset used for CNN training.
    \end{minipage}
\end{table}

\clearpage
\begin{table}[!ht]
    \centering
    \caption{Overview of observational and reanalysis data used in this study.}
    \label{tab:observations}
    \begin{tabular}{l c l}
        Dataset & Period & Reference \\\hline
        ERA5 & 1940-2025 & \cite{Hersbach20} \\
        JRA-3Q & 1948-2025 & \cite{Kosaka24} \\
        MERRA2 & 1980-2025 & \cite{Gelaro2017} \\
        DCENT-I & 1850-2025 & \cite{DCENTdata} \\
        NOAAGlobalTemp & 1850-2025 & \cite{NOAAGlobalTemp} \\
        HadCRUT5.1.0.0${}^\ast$ & 1979-2025 & \cite{Morice21} \\\hline
        DEEP-C & 1985-2000 & \cite{DEEPCdata} \\
        CERES-EBAF4.2.1 & 2001-2025 & \cite{CERESEBAF42} \\
        Effective radiative forcing & 1985-2025 & \cite{Forster26} \\
    \end{tabular}
    \begin{justify}
        ${}^\ast$Starting in 1979, HadCRUT5 has less than \SI{4}{\percent} of global grid cells missing. We fill these missing values using NOAAGlobalTemp data. Setting these values to climatology instead does not affect our results. Most of the missing values are located in the Southern Ocean, which contribute little to the CNN's predicted radiation.
    \end{justify}
\end{table}

\clearpage
\begin{table}[p]
    \centering
    \def\draftskip{12pt}
    \caption{Radiative trends over 2001--2025 using the forced-trained CNNs,
    corresponding to Fig.~2 in the main text. Values are central estimates
    with 5th--95th percentile uncertainty bounds in brackets, in
    W\,m$^{-2}$/decade. Bold estimates have uncertainty intervals that
    exclude zero.}
    \label{tab:trends-forced}
    \fontsize{10}{13}\selectfont
    \setlength{\tabcolsep}{3pt}
    \renewcommand{\arraystretch}{1.12}
    \begin{tabular}{@{} l
        r@{\hspace{8pt}}c @{\hspace{14pt}}
        r@{\hspace{8pt}}c @{\hspace{14pt}}
        r@{\hspace{8pt}}c @{}}
        \toprule
        Quantity
        & \multicolumn{2}{c}{Net}
        & \multicolumn{2}{c}{Shortwave}
        & \multicolumn{2}{c}{Longwave} \\
        \midrule
        \multicolumn{7}{l}{\textbf{Global mean}} \\[2pt]
        $\dot I$
        & {\boldmath$0.33$}  & $[0.20,\,0.46]$
        & $0.06$              & $[-0.04,\,0.17]$
        & {\boldmath$0.27$}  & $[0.25,\,0.29]$ \\
        $\dot A$
        & {\boldmath$0.42$}  & $[0.14,\,0.73]$
        & {\boldmath$0.70$}  & $[0.27,\,1.12]$
        & $-0.28$             & $[-0.60,\,0.03]$ \\
        $\dot F$
        & {\boldmath$0.75$}  & $[0.50,\,1.04]$
        & {\boldmath$0.76$}  & $[0.34,\,1.16]$
        & $-0.01$             & $[-0.33,\,0.30]$ \\
        $\dot R$
        & {\boldmath$-0.30$} & $[-0.53,\,-0.11]$
        & $0.12$              & $[-0.10,\,0.45]$
        & {\boldmath$-0.41$} & $[-0.63,\,-0.22]$ \\
        $\dot N$
        & {\boldmath$0.45$}  & $[0.29,\,0.62]$
        & {\boldmath$0.88$}  & $[0.56,\,1.19]$
        & {\boldmath$-0.42$} & $[-0.67,\,-0.18]$ \\
        \midrule
        \multicolumn{7}{l}{\textbf{Northern Hemisphere}} \\[2pt]
        $\dot I$
        & {\boldmath$0.37$}  & $[0.23,\,0.51]$
        & $0.11$              & $[-0.01,\,0.24]$
        & {\boldmath$0.26$}  & $[0.24,\,0.27]$ \\
        $\dot A$
        & {\boldmath$0.36$}  & $[0.05,\,0.66]$
        & {\boldmath$0.67$}  & $[0.21,\,1.12]$
        & $-0.31$             & $[-0.65,\,0.01]$ \\
        $\dot F$
        & {\boldmath$0.73$}  & $[0.45,\,1.00]$
        & {\boldmath$0.78$}  & $[0.34,\,1.22]$
        & $-0.06$             & $[-0.39,\,0.27]$ \\
        $\dot R$
        & {\boldmath$-0.25$} & $[-0.46,\,-0.07]$
        & $0.25$              & $[-0.01,\,0.62]$
        & {\boldmath$-0.49$} & $[-0.77,\,-0.25]$ \\
        $\dot N$
        & {\boldmath$0.48$}  & $[0.29,\,0.67]$
        & {\boldmath$1.03$}  & $[0.70,\,1.35]$
        & {\boldmath$-0.55$} & $[-0.75,\,-0.34]$ \\
        \midrule
        \multicolumn{7}{l}{\textbf{Southern Hemisphere}} \\[2pt]
        $\dot I$
        & {\boldmath$0.29$}  & $[0.18,\,0.40]$
        & $0.01$              & $[-0.08,\,0.11]$
        & {\boldmath$0.28$}  & $[0.25,\,0.31]$ \\
        $\dot A$
        & {\boldmath$0.47$}  & $[0.13,\,0.85]$
        & {\boldmath$0.72$}  & $[0.32,\,1.07]$
        & $-0.26$             & $[-0.57,\,0.06]$ \\
        $\dot F$
        & {\boldmath$0.76$}  & $[0.44,\,1.13]$
        & {\boldmath$0.73$}  & $[0.35,\,1.07]$
        & $0.02$              & $[-0.29,\,0.33]$ \\
        $\dot R$
        & {\boldmath$-0.34$} & $[-0.65,\,-0.09]$
        & $0.00$              & $[-0.29,\,0.34]$
        & {\boldmath$-0.32$} & $[-0.52,\,-0.11]$ \\
        $\dot N$
        & {\boldmath$0.42$}  & $[0.22,\,0.62]$
        & {\boldmath$0.72$}  & $[0.55,\,0.90]$
        & {\boldmath$-0.30$} & $[-0.53,\,-0.06]$ \\
        \bottomrule
    \end{tabular}
\end{table}

%
%

\clearpage
\twocolumn
\setstretch{1.1}
\bibliographystyle{ametsocV6}

\end{document}